\documentclass[]{aastex701}
\usepackage{amsmath}
\usepackage{layouts}
\usepackage{mathtools}
\usepackage{appendix}
\let\tablenum\relax
\usepackage{siunitx}
\usepackage{natbib}
\DeclareSIUnit{\gauss}{G}
\DeclareSIUnit{\maxwell}{Mx}
\DeclareSIUnit{\pixel}{pix}
\DeclareSIUnit{\erg}{erg}

\newcommand\C{\mathcal{C}}
\newcommand\abs[1]{\left|#1\right|}
\newcommand\B{\boldsymbol{B}}
\newcommand\V{\mathcal{V}}
\newcommand\dV{\partial\mathcal{V}}
\newcommand\J{\boldsymbol{J}}
\newcommand\R{\boldsymbol{r}}

\newcommand\del{\boldsymbol{\nabla}}

\begin{document}

\title{An Improved Green's Function for Solar Potential Field Extrapolation}
\author[0000-0002-6495-4685]{Johnathan R. Stauffer}
\affiliation{Naval Research Laboratory, 4555 Overlook Avenue SW, Washington, DC 20375, USA}
\email{johnathan.r.stauffer.ctr@us.navy.mil}
\author[0000-0002-4459-7510]{Mark G. Linton}
\affiliation{Naval Research Laboratory, 4555 Overlook Avenue SW, Washington, DC 20375, USA}
\email{mark.g.linton.civ@us.navy.mil}

\correspondingauthor{Johnathan R. Stauffer}
\email{johnathan.r.stauffer.ctr@us.navy.mil}
\begin{abstract}
In magnetostatics, a potential (i.e. curl-free) magnetic field in a given volume $\V$ represents  the minimum energy state for a given distribution of magnetic flux on the bounding surface of that volume. Therefore, they are often chosen as a reference field for the calculation of the free magnetic energy in studies of solar active regions. However, the limitations of solar observing -- namely, the discretization of the observed magnetic field and incomplete boundary information -- break this uniqueness and necessitate the use of approximate numerical methods to compute the potential field. In this work, we present a novel Green's function kernel for the calculation of potential fields in the local Cartesian approximation which outperforms the traditional monopole kernel. We apply this new Green's function to re-calculate photospheric shear and excess energy in a sample of 166 active regions, finding that the use of an inaccurate potential field in the official SHARP data processing pipeline results in inaccurate estimates of several SHARP parameters.
\end{abstract}

\section{Introduction} \label{sec:intro}

Potential (i.e., current-free) magnetic fields hold special significance in studies of the solar corona. Since they reflect the minimum energy state of the magnetic field in a volume $\V$ for a given distribution of magnetic flux on the bounding surface $\dV$ of that volume \citep[Chapter 3.3]{priest}, potential fields are often used as a reference for the calculation of the ``free'' magnetic energy stored within solar active regions. Additionally, since they can be calculated uniquely from the radial component of the magnetic field observed in the solar photosphere (which defines a closed, approximately spherical surface), which shows little evolution during solar flares \citep[e.g.,][]{flare}, potential fields are a particularly useful reference for the calculation of energy release in the solar atmosphere.

A magnetic field $\B_0$ which is potential in a volume $\V$ has a scalar potential which satisfies Laplace's equation:
\begin{equation}\label{eqn:laplace}
    \B_0=-\del\psi,\del\cdot\B_0=0\implies\nabla^2\psi=0~\forall\R\in\V.
\end{equation}
This construction ensures that $\del\times\B_0\equiv\mu_0\J=0$ for all points $\R\in\V$, such that $\V$ is current-free. $\B_0$ is unique so long as either $\psi$ or $\B_0\cdot\hat{n}\equiv-\partial_n\psi$ (where $\hat{n}$ denotes the inward-oriented normal vector) is known on the closed boundary $\dV$ \citep[Chapter 1.9]{jackson}. In the solar case, it is most common to specify $B_r$ in the solar photosphere ($r=R_\odot$, or $z=0$ in the local Cartesian approximation) and $\psi=0$ on an arbitrary upper boundary -- either as $r,z\rightarrow\infty$ or at a finite ``source surface'', usually taken to be $R_{SS}\equiv2.5R_\odot$ \citep[a Potential Field Source Surface, or PFSS, model;][]{SS1,SS2}. In either case, $\psi$ may be calculated by a convolution of the normal field at the bottom boundary ($\abs{\R'}=R_\odot$ or $z'=0$):
\begin{equation}\label{eqn:GF}
    \psi(\R)=\oint_{\dV}B_n(\R')G(\R-\R')d^2r'\iff\B_0=-\del\psi=\oint_{\dV}B_n(\R')\left[-\del{G}(\R-\R')\right]d^2r'.
\end{equation}
Note that the gradient operator (which operates on $\R$ but not $\R'$) may be applied after the convolution (i.e. on $\psi$) or directly on the kernel $G(\R-\R')$, referred to as the Green's function (GF). $G(\R-\R')$ represents the potential produced by a point-like source at the bottom boundary (likewise, $\boldsymbol{G}\equiv-\del{G}$ represents the field of the elementary source), and must satisfy:
\begin{subequations}
    \begin{equation}
        \nabla^2G(\R-\R')=0~\forall\R\in\V, 
    \end{equation}
    \begin{equation}
        \lim_{\abs{\R-\R'}\rightarrow\infty}G(\R-\R')=0,
    \end{equation}
    and
    \begin{equation}\label{eqn:neumann}
        -\partial_nG(\R-\R')=\delta(\R-\R')~\forall\R\in\dV,
    \end{equation}
\end{subequations}
where $\delta(\boldsymbol{r})$ is the (two-dimensional) Dirac delta function. In the case of an ordinary (non-PFSS) potential field, it can be shown that the appropriate GF in the local Cartesian approximation is the potential produced by a magnetic monopole embedded in the surface \citep[e.g.,][]{schmidt}:
\begin{equation}\label{eqn:GFint}
    G(\R-\R')=\frac{1}{2\pi\abs{\R-\R'}}\implies\psi(\R)=\iint_{\dV}\frac{B_z(\R')}{2\pi\abs{\R-\R'}}dx'dy'.
\end{equation}
While exact solutions to Equation \eqref{eqn:GFint} exist in select (usually symmetric) cases, most boundary conditions necessitate the use of approximate or numerical methods. This is especially true in the solar case, where the boundary field is known only on a discrete set of points -- for the case of a magnetic field sampled on a uniform grid with spacing $\Delta$ (e.g., the pixels of a magnetogram, or the grid cells of a simulation), the integral in Equation \eqref{eqn:GF} becomes:
\begin{equation}\label{eqn:GFsum}
    \psi(\R_{nm})=\sum_i\sum_jB_z(\R_{ij})\tilde{G}(\R_{nm}-\R_{ij})\Delta^2\iff\B_0=-\del\psi(\R_{nm})=-\sum_i\sum_jB_z(\R_{ij})\del\tilde{G}(\R_{nm}-\R_{ij})\Delta^2,
\end{equation}
Likewise, the Neumann boundary condition must be modified:
\begin{equation}\label{eqn:Dneumann}
    -\partial_z\tilde{G}(\R_{nm}-\R_{ij})=\frac{1}{\Delta^2} \delta_{in}\delta_{jm}.
\end{equation}
Here, $\R_{ij}$ is analagous to the integration variable $\R'$ in Equation \eqref{eqn:GF}, while $\R_{nm}$ is analagous to the output coordinate $\R$ (in both cases, the indices refer to the coordinates of a pixel in the observational grid). Note that the Dirac delta on the right-hand side of Equation \eqref{eqn:neumann} has been replaced by two Kronnecker delta functions ($\delta_{ij}$ equals one where $i=j$ and zero elsewhere).

Plugging the monopole GF described by Equation \eqref{eqn:GFint} into the summand of Equation \ref{eqn:GFsum}, one finds that the value of $\psi$ (and therefore $\B_0$) diverges in the boundary plane. This is due to the presence of the singularity at the origin of the GF kernel ($\R_{nm}=\R_{ij}$).\footnote{While this singularity is also present in the continuous case, $\psi$ is well-defined there due to the convolution of the GF with a continuous flux distribution (analogous to a surface charge distribution in electrostatics) rather than a discrete set of finite monopole charges.} Therefore, \citet{sakurai} devised a modified kernel which circumvents this problem by submerging the singularity a distance $d=\Delta/\sqrt{2\pi}$ below the boundary layer:
\begin{equation}\label{eqn:sakurai}
    \tilde{G}(\R_{nm}-\R_{ij})=\frac{1}{2\pi\abs{\R_{nm}-\R_{ij}+d\hat{z}}}.
\end{equation}
Note that the boundary point $\R_{i,j}$ no longer coincides with the origin of the GF, which is located below the boundary -- while this ensures a convergent solution for $\psi$, we note that this kernel does not represent a true GF. This may be seen by evaluating $-\partial_z\tilde{G}$ (i.e., the normal field produced by a single flux element), which is nonzero everywhere on the lower boundary:
\begin{equation}
    \left.-\partial_z\tilde{G}\right|_{z=0}=\frac{d}{2\pi\abs{\R_{nm}-\R_{ij}+d\hat{z}}^3}>0~\forall\R_{nm},\R_{ij}.
\end{equation}
A potential field calculated using this method will not match the flux distribution of the observed magnetogram, thereby limiting its utility as a reference field. Despite this, the submerged monopole solution has seen wide adoption in studies of active region magnetic fields \citep[e.g.,][]{ref1}, coronal structure \citep[e.g.,][]{ref2}, solar flares \citep[e.g.,][]{ref3}, and more. Additionally, a ``shallow monopole'' kernel (given by Equation \eqref{eqn:sakurai} for $d=10^{-3}\Delta$) is used in the Spaceweather HMI Active Region Patch \citep[SHARP;][]{bobra} pipeline to calculate several of its active region parameters -- a dataset which is commonly used in statistical and machine-learning applications relating to flare prediction \citep[e.g.,][]{flarepred} and space weather forecasting \citep[e.g.,][]{swpred}.

In this letter, we present a true, closed-form GF for the calculation of potential fields in the local Cartesian approximation. This solution, which is based on the magnetic field produced by a semi-infinite square solenoid and is expressible in terms of elementary functions, is detailed in Section \ref{sec:meth}. Its accuracy is evaluated against the submerged monopole solution in Section \ref{sec:eval} using an analytical test field, finding that both the deep \citep{sakurai} and shallow \citep{bobra} monopole kernels produce significant inaccuracies in the reconstructed potential field. In Section \ref{sec:disc}, we demonstrate the real-world impact of this problem by calculating ``corrected'' values for four SHARP parameters relating to the photospheric shear and excess energy density, finding that the inaccurate potential used by the SHARP pipeline significantly affects their predictive power. Finally, we conclude in Section \ref{sec:conc} by summarizing our major results and suggesting several fixes for the SHARP pipeline.

\section{The solenoid Green's function}\label{sec:meth}
In the approach described above, the scalar potential is calculated through the discrete convolution of a magnetogram with a discrete GF, defined in analogy to Equation \eqref{eqn:GFint}. Alternatively, one may use the observed flux distribution (which is measured on a discrete set of points) to construct a continuous flux distribution function for which Equation \eqref{eqn:GFint} may be solved analytically.

Consider the case of a normal field $B_{z,\mathrm{obs}}(x_i,y_j)$ observed on a uniform grid with spacing $\Delta$. This discrete ``magnetogram'' may be extended to a continuous flux distribution by assuming that the measured field is uniformly distributed within each grid cell:
\begin{equation}\label{eqn:Bz}
    B_z(x,y,0)=\sum_{i,j}B_{z,\mathrm{obs}}(x_i,y_j)\Theta\left(\frac{\Delta}{2}-\abs{x-x_i}\right)\Theta\left(\frac{\Delta}{2}-\abs{y-y_j}\right),
\end{equation}
where the Heaviside step function $\Theta(u)$ equals one for $u>0$ and zero elsewhere. Substituting Equation \eqref{eqn:Bz} into the integrand in the right-hand side of Equation \eqref{eqn:GFint}, we find the following expression for the scalar potential:

\begin{equation}\label{eqn:psi}
    \psi(x,y,z)=\int_{-\infty}^\infty{dx'}\int_{-\infty}^\infty{dy'}\frac{\sum_{i,j}B_{z,\mathrm{obs}}(x_i,y_j)\Theta\left(\frac{\Delta}{2}-\abs{x'-x_i}\right)\Theta\left(\frac{\Delta}{2}-\abs{y'-y_j}\right)}{2\pi\sqrt{(x-x')^2+(y-y')^2+z^2}}.
\end{equation}
By changing the order of operations, Equation \eqref{eqn:psi} may be recast from a single integral over the full boundary into a series of finite surface integrals, each of which covers a single grid cell:
\begin{subequations}
\begin{align}
    \psi(x,y,z)&=\sum_{i,j}\int_{-\infty}^\infty{dx'}\int_{-\infty}^\infty{dy'}\frac{B_{z,\mathrm{obs}}(x_i,y_j)\Theta\left(\frac{\Delta}{2}-\abs{x'-x_i}\right)\Theta\left(\frac{\Delta}{2}-\abs{y'-y_j}\right)}{2\pi\sqrt{(x-x')^2+(y-y')^2+z^2}}\\
    &=\sum_{i,j}\frac{B_{z,\mathrm{obs}}(x_i,y_j)}{2\pi}\int_{x_i-\Delta/2}^{x_i+\Delta/2}{dx'}\int_{y_j-\Delta/2}^{y_j+\Delta/2}{dy'}\frac{1}{\sqrt{(x-x')^2+(y-y')^2+z^2}}\\
    &=\sum_{i,j}\frac{B_{z,\mathrm{obs}}(x_i,y_j)}{2\pi}\underbrace{\int_{-\Delta/2}^{\Delta/2}{du}\int_{-\Delta/2}^{\Delta/2}{dv}\frac{1}{\sqrt{((x-x_i) - u)^2+((y-y_j) - v)^2+z^2}}}_{I(x-x_i,y-y_j,z)},\label{eqn:psi2}
\end{align}
where $u=x'-x_i$ and $v=y'-y_j$. Note that $B_z(x_i,y_j)$ does not depend on the primed integration variables, such that it can be pulled out of the integral. 
\end{subequations}
The integrand in Equation \eqref{eqn:psi2} may be evaluated analytically, in analogy to the electrostatic potential of a unit square of uniform charge density \citep{squarecharge}: 
\begin{equation}\label{eqn:integral}
    I(x-x_i,y-y_j,z)=\frac{\Delta}{2}\sum_{k,l=1}^2F\left(\frac{2z}{\Delta},1+(-1)^{k}\frac{2(x-x_i)}{\Delta},1+(-1)^{l}\frac{2(y-y_j)}{\Delta}\right),
\end{equation}
where 
\begin{equation}
    F(a,b,c)=b\sinh^{-1}\left(\frac{c}{\sqrt{a^2+b^2}}\right)+c\sinh^{-1}\left(\frac{b}{\sqrt{a^2+c^2}}\right) - a\tan^{-1}\left(\frac{bc}{a\sqrt{a^2+b^2+c^2}}\right).
\end{equation}
Together, Equations \eqref{eqn:psi2} and \eqref{eqn:integral} allow for the computation of the scalar potential at any point $z\ge0$. However, we note that, in general, the surface field calculated from this expression will be discontinuous at the cell boundaries (due to the step discontinuity in the normal field strength). Therefore, we restrict ourselves to calculating the scalar potential on the original observational grid:
\begin{equation}\label{eqn:psi3}
    \psi(x_n,y_m,z) = \sum_{i,j}\frac{B_{z,\mathrm{obs}}(x_i,y_j)}{2\pi}\left(\frac{\Delta}{2}\sum_{k,l=1}^2F\left(\frac{2z}{\Delta},1+(-1)^{k}\frac{2(x_n-x_i)}{\Delta},1+(-1)^{l}\frac{2(y_m-y_j)}{\Delta}\right)\right)
\end{equation}
Here, we use the indices $n,m$ to avoid confusion with the summand indices $i,j$. 

From the result in Equation \eqref{eqn:psi3}, we can calculate a potential field which exactly matches the observed boundary. By comparing its form with that of Equation \eqref{eqn:GFsum}, we note that this solution may be recast in terms of a discrete Green's function convolution:
\begin{subequations}\label{eqn:solenoid}
    \begin{equation}\label{eqn:solenoidPsi}
    \psi(\R_{nm}) = \sum_{i,j}B_z(\R_{ij})\tilde{G}_\square(\R_{nm}-\R_{ij})\Delta^2,
    \end{equation}
    where    
    \begin{equation}\label{eqn:solenoidGF}
        \tilde{G}_\square(\R_{nm}-\R_{ij})\equiv\frac{1}{4\pi\Delta}\sum_{k,l=1}^2F\left(\frac{2z}{\Delta},1+(-1)^{k}\frac{2(x_n-x_i)}{\Delta},1+(-1)^{l}\frac{2(y_m-y_j)}{\Delta}\right)
    \end{equation}
\end{subequations}
In fact, this expression represents the scalar potential produced by square solenoid source (rather than the standard monopole source) -- hence, we term it the \textit{solenoid Green's function}.
\subsection{Comparison of the solenoid and monopole Green's functions}
\begin{figure*}
    \centering
    \includegraphics[width=\linewidth]{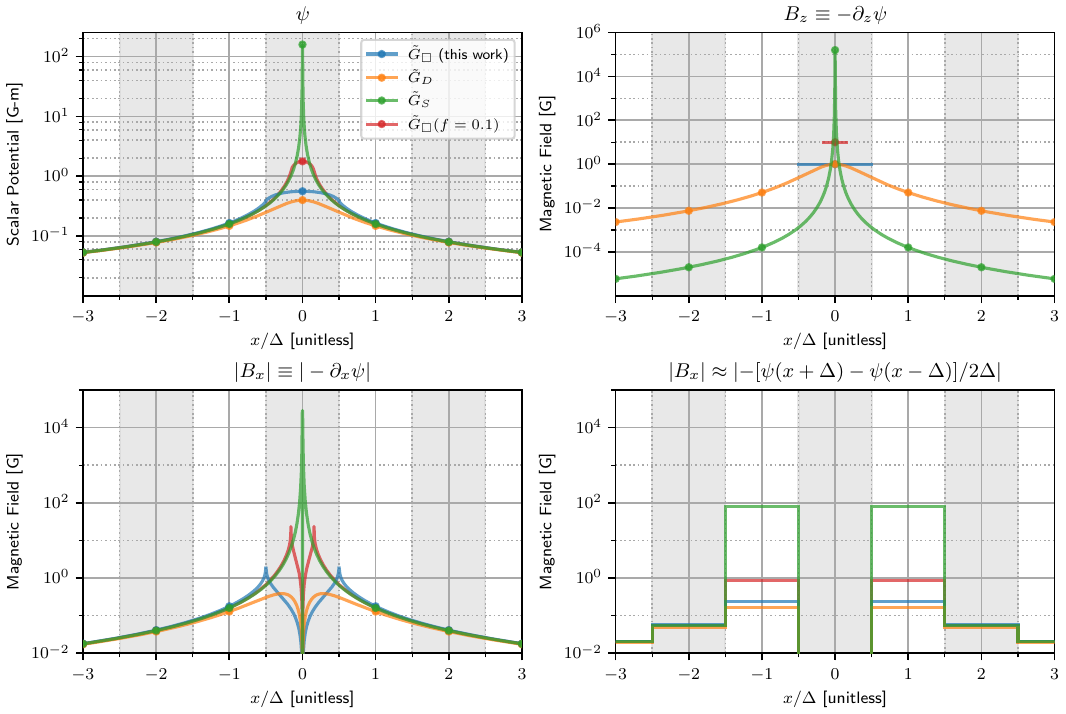}
    \caption{\textit{Top left}: the scalar potential produced along the $x$-axis  by a unit flux element, calculated using the three GFs considered in this work: (1) a rectangular solenoid ($\tilde{G}_\square$, in blue; Equation \eqref{eqn:solenoidGF}), (2) a deep monopole ($\tilde{G}_D$, in orange; Equation \eqref{eqn:sakurai} for $d=\Delta/\sqrt{2\pi}$), and (3) a shallow monopole ($\tilde{G}_S$, in green; Equation \eqref{eqn:sakurai} for $d=10^{-3}\Delta$). Additionally, a modified solution using $\tilde{G}_\square$ to model a magnetic field with non-unity magnetic filling factor (see Section \ref{sec:ff}) is shown in red. The value of the GFs at the center of each grid cell (alternating shading) is marked with a dot. \textit{Top right}: the exact vertical flux produced by each Green's function for an individual flux element of unit strength. \textit{Bottom left}: the exact horizontal field magnitude for a unit flux element. \textit{Bottom right}: the horizontal field magnitude estimated using a second-order finite difference gradient of the scalar potential.}
    \label{fig:GFs}
\end{figure*}
The top left panel of Figure \ref{fig:GFs} shows the scalar potential of a unit flux element (i.e. a magnetogram which is zero everywhere except for one pixel with unit flux), calculated using $\tilde{G}_\square$ GF (blue) as well as the deep monopole (orange; hereafter $\tilde{G}_D$) and shallow monopole (green; hereafter $\tilde{G}_S$) GFs described in Equation \ref{eqn:sakurai} for monopole depths of $d=\Delta/\sqrt{2\pi}$ and $d=10^{-3}\Delta$, respectively. Similarly, their corresponding vertical and horizontal magnetic fields are plotted in the top right and bottom left panels, respectively. While all three solutions produce nearly-identical values of $\psi$ in the far-field limit ($\abs{x}\gg\Delta$), they produce significantly different vertical field signatures -- while $\tilde{G}_\square$ produces a uniform field in the origin cell (as designed), $\tilde{G}_D$ and $\tilde{G}_S$ produce nonzero vertical field everywhere along the boundary. While $\tilde{G}_S$ keeps most of the flux near the origin (more than \SI{99}{\percent}, compared to only \SI{42}{\percent} for $\tilde{G}_D$), it produces a near-singular potential which is poorly resolved on the observational grid -- therefore, estimates of the horizontal field components using this GF are prone to large discretization errors. This is demonstrated in the bottom right panel of Figure \ref{fig:GFs}, which shows $B_x$ calculated using a second order finite difference derivative of the scalar potentials shown in the top left panel -- while the values calculated using $\tilde{G}_\square$ and $\tilde{G}_D$ largely agree with each other (and with the analytically calculated values in the bottom left panel), the value calculated from $\tilde{G}_S$ shows significant deviation.

\subsection{Potential field extrapolations including the magnetic filling factor}\label{sec:ff}
In the derivation above, we have assumed that the magnetic flux measured in a particular grid cell is uniformly distributed -- that is, each cell has a ``magnetic filling factor'' ($f$) of unity. While this assumption is appropriate for use with simulated magnetograms or with observations of resolved structures (such as sunspots), there may be cases where magnetic flux is distributed non-uniformly within a grid cell (such as in low-resolution observations of the quiet Sun). In these scenarios, using $f<1$ may be performed by substituting $\Delta\rightarrow\Delta\sqrt{f}$ in Equations \eqref{eqn:solenoid} (such that the GF corresponds to a solenoid with a cross sectional area of $f\Delta^2$). One such example is plotted in red in Figure \ref{fig:GFs}, denoting the solution for $f=0.1$. We note that the scalar potential (top left) and magnetic field ($B_z$, top right; $B_x$, bottom left) produced by this solution are most similar to those produced by the shallow monopole solution (compare the red and green lines in the top left panel). This is intuitive, as both Green's functions produce solutions where the magnetic field is concentrated at sub-grid scales near the origin -- in fact, in the limit of infinitely-concentrated field ($f\rightarrow0^+$ for the solenoid GF and $d\rightarrow0^-$ for the monopole GF), both solutions approach the embedded monopole GF introduced by \citet{schmidt}. Correspondingly, we note that the sub-grid spatial scales implicit in the $f<1$ solenoid GF can result in similarly inaccurate numerical estimates of $B_x$ and $B_y$ (bottom right). Therefore, when such potential field solutions are desired, one should utilize analytic derivatives of the solenoid GF to derive the horizontal field.

Lastly, we note that significant deviations in the horizontal field between the $f=1$ and $f=0.1$ solenoid solutions are only visible within the origin cell ($\abs{x/\Delta}\lesssim0.5$). At $\abs{x/\Delta}=1$, these two solutions differ by less than \SI{10}{\percent}. These differences lessen further from the origin (including with increasing height).

\section{Evaluation \& Comparison of Potential field extrapolation methods}\label{sec:eval}
\subsection{Analytical Test Model}
\begin{figure*}
    \centering
    \includegraphics[width=\linewidth]{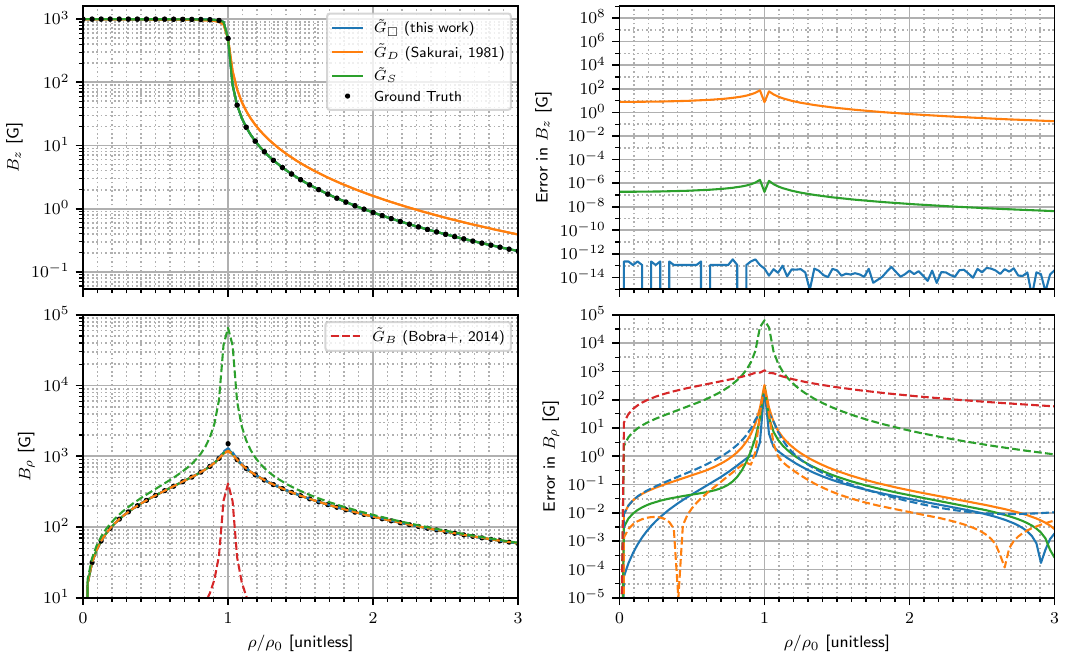}
    \caption{The performance of the three GFs in reconstructing $B_z$ (top) and $B_\rho$ (bottom) described by the analytical model in Equations \eqref{eqn:model}. In the left column, the exact model values are shown in black (plotted every other cell) while the reconstructions are shown using the same colors as Figure \ref{fig:GFs} (with dashed lines denoting the use of finite-difference methods). The absolute error in each field component is shown in the right column. In the lower left panel, the additional red dashed line shows the radial potential field produced by the re-normalized Green's function described in \citet{bobra} and implemented in \citet{sharp}, as given in Equation \eqref{eqn:bobra}. Due to the axial symmetry of the input model and the Green's functions used in this work, all models produce azimuthal fields on the order of \SI{1E-5}{\gauss} or smaller -- therefore, $\B_\phi$ is not plotted here.}
    \label{fig:perf}
\end{figure*}
In order to compare the performance of the GF extrapolations described above, we first apply them to a known potential field. For this purpose, we use the field of a semi-infinite solenoid with a circular cross-section \citep[adapted from Equations (205) - (208) of][]{solenoid} of radius $\rho_0$ aligned with the $z$-axis and extending from $z=-z_0$ to $-\infty$:
\begin{subequations}\label{eqn:model}
    \begin{equation}
        B_{\rho}(\rho,\phi,z)=B_0\left\{\frac{2\rho_0}{\pi\sqrt{(\rho+\rho_0)^2+(z+z_0)^2}}\left[\left(\frac{2}{m}-1\right)K(m)-\frac{2}{m}E(m))\right]\right\},
    \end{equation}
    \begin{equation}
        B_{z}(\rho,\phi,z)=B_0\left\{\Theta\left(\rho_0-\rho\right) - \frac{(z+z_0)}{\pi\sqrt{(\rho+\rho_0)^2+(z+z_0)^2}}\left[K(m) + \frac{\rho_0^2 -\rho^2}{(\rho+\rho_0)^2}\Pi(u, m)\right]\right\},
    \end{equation}
    \begin{equation}
        B_{\phi}(\rho,\phi,z)=0,
    \end{equation}
    where $(\rho,\phi,z)$ define a cylindrical coordinate system centered on the symmetry axis of the solenoid, 
    \begin{equation}
        m=\frac{4\rho_0\rho}{(\rho+\rho_0)^2+(z+z_0)^2},~u=\frac{4\rho_0\rho}{(\rho+\rho_0)^2},
    \end{equation}
    and
    \begin{equation}
        K(m)=\int_0^1\frac{dt}{\sqrt{(1-t^2)(1-mt^2)}},~E(m)=\int_0^1\frac{\sqrt{1-mt^2}}{\sqrt{1-t^2}}dt,~\Pi(u,m)=\int_0^1\frac{dt}{(1-ut^2)\sqrt{(1-t^2)(1-mt^2)}}
    \end{equation}
    are the Legendre form of the complete elliptic integrals of the first, second, and third kind respectively. 
\end{subequations}
The left column of Figure \ref{fig:perf} shows the radial profile of $B_z$ and $B_\rho$ (black dots) in the $z=0$ plane for $\rho_0=\SI{10}{\mega\meter}$, $B_0=\SI{1000}{\gauss}$ and $z_0=10^{-2}\rho_0=\SI{100}{\kilo\meter}$, evaluated in the $z=0$ plane on a $256\times256$ pixel grid with spacing $\Delta=(1/32)\rho_0=\SI{312}{\kilo\meter}$. When evaluated on such a grid, Equations \eqref{eqn:model} define a synthetic ``vector magnetogram'' analogous to those observed by the Helioseismic and Magnetic Imager onboard the Solar Dynamics Observatory \citep[SDO/HMI;][]{hmi}, which produces magnetic field maps at a resolution of $\Delta\approx\SI{360}{\kilo\meter}$ on the solar surface. 
Since the source currents for this magnetic field are contained entirely below the $z=0$ plane, we know that it represents a potential field in the volume $z\ge0$. Therefore, any discrepancy between Equations \eqref{eqn:model} and a given GF solution must be due either to: (1) discretization error (i.e. from the sparse sampling of the model $B_z$), or (2) the inaccuracy of the GF. 

\subsection{Results}\label{eval:res}
Using the $z$ component of the vector magnetogram constructed above, the potential field in the $z=0$ plane was reconstructed using: (1) $\tilde{G}_\square$ (Equation \eqref{eqn:solenoidGF}),\footnote{Note that this corresponds to the $f=1$ solenoid solution described in Section \ref{sec:meth}, which is the appropriate choice for the smooth flux distribution produced by the analytical model presented in Equations \eqref{eqn:model}.} (2) $\tilde{G}_D$ (Equation \eqref{eqn:sakurai}; $d=\Delta/\sqrt{2\pi}$), and (3) $\tilde{G}_S$ (Equation \eqref{eqn:sakurai}; $d=10^{-3}\Delta)$. For each kernel, $B_x,B_y$ and $B_z$ were calculated by the convolution of $B_{z,0}$ with $\boldsymbol{\tilde{G}}(\R-\R')\equiv-\del\tilde{G}(\R-\R')$ (hereafter referred to as ``direct'' calculation of the potential field) and $\psi$ was calculated by convolution with $\tilde{G}(\R-\R')$ -- numerical (or ``indirect'') estimates of $B_x$ and $B_y$ were then calculated from $\psi$ using a second-order centered finite difference derivative.\footnote{Indirect estimates of $B_z$ were not analyzed -- because the extrapolation procedure can be used to calculate $\psi$ at any value $z>0$, arbitrary accuracy can be achieved by calculating $\psi$ at a height just above $z=0$.}

The colored lines in Figure \ref{fig:perf} show the performance of each model in reconstructing the analytic model described by Equations \eqref{eqn:model}. Examining the reconstruction of $B_z$ (top row), we note that both the solenoid (blue) and shallow monopole (green) GFs perform better than the deep monopole (orange) in reconstructing the vertical field. As discussed in Section \ref{sec:meth}, the submerged monopole produces nonzero normal field everywhere on the boundary (see the top right panel of Figure \ref{fig:GFs} and the related discussion). The use of a shallow monopole reduces the amount of spurious flux induced on the boundary, leading to a significantly more accurate reconstruction -- for this reason, a shallow monopole solution was chosen for use in the SHARP pipeline \citep{bobra,sharp}. However, we note that the solenoid GF is capable of reproducing $B_z$ to machine precision. 

In contrast, the direct reconstructions of $B_\rho$ (bottom row; solid lines) largely agree with each other. Significant errors are only seen at $\rho\approx \rho_0$ where the radial field is strongest, showing errors of \SI{253}{\gauss} (\SI{17}{\percent}; solenoid), \SI{280}{\gauss} (\SI{19}{\percent}; shallow monopole) and \SI{325}{\gauss} (\SI{20}{\percent}; deep monopole). However, when calculated indirectly (i.e. through numerical differentiation of the estimated scalar potential; dashed lines), different behavior is observed: while the solenoid and deep monopole GFs show similar errors (\SI{205}{\gauss} or\SI{14}{\percent}, and \SI{304}{\gauss} or\SI{20}{\percent}, respectively), the shallow monopole solution differs by over an order of magnitude (\SI{8.4E4}{\gauss} or \SI{5400}{\percent}, corresponding to a 55-fold increase). This is due to the fact that the shallow monopole GF is under-resolved. As shown in the top-left panel of Figure \ref{fig:GFs}, the placement of the monopole source so close to the boundary leads to a strongly peaked potential which only has significant contributions from the central grid cell. Therefore, the derived scalar potential in the photosphere is approximately proportional to the observed $B_z$ distribution, and the corresponding transverse field is likewise proportional to the gradient of $B_z$. Furthermore, since the form of the GF is independent of the grid-spacing, these discretization errors do not improve with resolution (unlike those introduced by the discretization of the lower boundary).

Finally, we note that the shallow monopole Green's function included within the SHARP pipeline \citep[hereafter $\tilde{G}_{B}$]{sharp} is normalized differently from $\tilde{G}_S$ as defined above:
\begin{equation}\label{eqn:bobra}
    \tilde{G}_B(\R_{nm}-\R_{ij}) \equiv\frac{d/\Delta}{\abs{\R_{nm}-\R_{ij}+d\hat{z}}}=\frac{2\pi d}{\Delta}\tilde{G}_S(\R_{nm}-\R_{ij})\approx\frac{1}{160}\tilde{G}_S(\R_{nm}-\R_{ij}).
\end{equation}
The field calculated (indirectly) from this solution is plotted in the bottom row of Figure \ref{fig:perf} (red dashed line). While the renormalization significantly reduces the maximum error in the retrieved $B_\rho$ (which is now underestimated by about a factor of $3$, such that the ``ground truth'' field is \SI{300}{\percent} higher than that recovered using $\tilde{G}_B$), this solution remains unable to properly reproduce the spatial variation of the horizontal field. Unlike the choice of monopole depth, this renormalization factor is not discussed in \citet{bobra} -- however, it seem likely it was included to account for the unrealistic horizontal field strengths predicted by numerically differentiating the shallow monopole potential (see the dashed green line in Figure \ref{fig:perf}). As we will show in the following section, the use of this GF results in significant changes to the SHARP estimates of an active region's free magnetic energy and shear.

\section{Impacts on photospheric proxies of magnetic energy and shear}\label{sec:disc}
As noted in the previous sections, the use of a shallow monopole kernel can yield inaccurate estimates of the transverse components of the potential field -- in particular, the use of finite-difference methods to calculate the horizontal (i.e. surface) field $\B_\perp$ from the scalar potential yields a surface field which closely resembles the gradient of the observed flux distribution. This result is of particular note, as such a method is used in the calculation of several active region parameters popularized by the Spaceweather HMI Active Region Patches \citep[SHARP;][]{bobra}: 
\begin{subequations}\label{eqn:sharp}
\begin{enumerate}
    \item TOTPOT, the area-integrated excess magnetic energy density in the photosphere:
    \begin{equation}
        \varepsilon_{tot}=\sum\frac{\abs{\B-\B_0}^2}{8\pi}\Delta^2,
    \end{equation}
    \item MEANPOT, the mean excess magnetic energy density in the photosphere:
    \begin{equation}
        \bar{\varepsilon}=\frac{1}{N}\sum\frac{\abs{\B-\B_0}^2}{8\pi},
    \end{equation}
    \item MEANSHR, the mean angle between the observed and potential field:
    \begin{equation}
        \bar{\Gamma}=\frac{1}{N}\sum\arccos\left(\frac{\B\cdot\B_0}{\abs{\B}\abs{\B_0}}\right),
    \end{equation}
    \item SHRGT45, the fractional area with a shear angle of greater than 45 degrees:
    \begin{equation}
        A_{\Gamma>45^\circ}=\frac{1}{N}\sum\begin{cases}1,~\Gamma>45^\circ\\0,~\Gamma<45^\circ\end{cases}.
    \end{equation}
\end{enumerate}
Here, $\B_0$ represents a chosen reference field, which is taken to be the potential field matching the observed vertical flux distribution (for example, one calculated using the Green's function methods described in Section \ref{sec:meth}). In all cases, the summations are performed over the $N$ active region pixels which have a high degree of confidence in the disambiguation of the transverse field. 
\end{subequations}
\subsection{Data Selection \& Parameter Calculation}
To examine the impact of $\B_0$ on the calculation of the SHARP parameters, we re-calculated $\varepsilon_{tot}$, $\bar{\varepsilon}$, $\bar{\Gamma}$, and $A_{\Gamma>45^\circ}$ for a representative sample of active regions using $\tilde{G}_\square$ (Equation \eqref{eqn:solenoidGF}). We first selected $193$ SHARPs (HARP numbers 3520 to 4969) which crossed the solar central meridian during the year 2014 and which were associated with at least one numbered NOAA active region (denoted by the \texttt{NOAA\_AR} keyword in the SHARP FITS header). We then plotted the flux-weighted heliographic longitude for each SHARP (sampled once a day at 18:48:00 UTC) and selected the time when it was closest to the central meridian for further analysis. Of these, we retained only SHARPS with flux-weighted longitudes within \SI{10}{\degree} of the central meridian, resulting in a final sample of 166 patches. We then downloaded the following data segments in the cylindrical equal-area (CEA) projection (series \texttt{hmi.sharp\_cea\_720s}): $B_r$, $B_\theta$, and $B_\phi$ (denoting the disambiguated vector magnetic field in spherical coordinates) as well as \texttt{conf\_disambig} and \texttt{bitmap} (which are used to define the mask for the calculation of the SHARP parameters). Additionally, we analyzed time-series observations of NOAA AR 12673 (HARP 7115) from 2017-08-30 12:00:00 UTC to 2017/09/08 12:00:00 UTC at a one-hour cadence. The Heliophysics Event Knowledgebase \citep[HEK;][]{hek} was used to identify a list of high-energy (GOES class M1.0 and above) flares associated with AR12673 during this time frame. Each downloaded SHARP was additionally classified according to the Hale classification \citep{hale} of its primary active region, obtained from the NOAA Solar Region Summary archive.\footnote{\url{https://www.spaceweather.gov/products/solar-region-summary}}

For each SHARP patch in our dataset, we utilized the \texttt{calculate\_sharpkeys} Python script provided by the SHARP software repository \citep{sharp} to calculate $\varepsilon_{tot}$, $\bar{\varepsilon}$, $\bar{\Gamma}$, and $A_{\Gamma>45^\circ}$ using two choices for the reference field $\B_0$:
\begin{enumerate}
    \item First, ``nominal'' values for these parameters were calculated using a potential field calculated using a shallow monopole Green's function (the \texttt{greenpot} subroutine provided by \texttt{calculate\_sharpkeys});
    \item Second, ``corrected'' values (denoted by a primed variable, e.g., $\varepsilon_{tot}'$) were calculated relative to a potential field calculated using the solenoid Green's function described in Equation \eqref{eqn:solenoidGF}.
\end{enumerate}
The parameters calculated in the first case were found to match their corresponding SHARP header keyword values to one part in $10^7$, characteristic of (single precision) floating point errors. This confirms that the Python code used here faithfully translates the official SHARP pipeline, and that any discrepancies seen between the nominal and corrected parameter values are indicative of inaccuracies introduced by the choice of reference field.

\subsection{Results}
\begin{figure*}
    \centering
    \includegraphics[width=\linewidth]{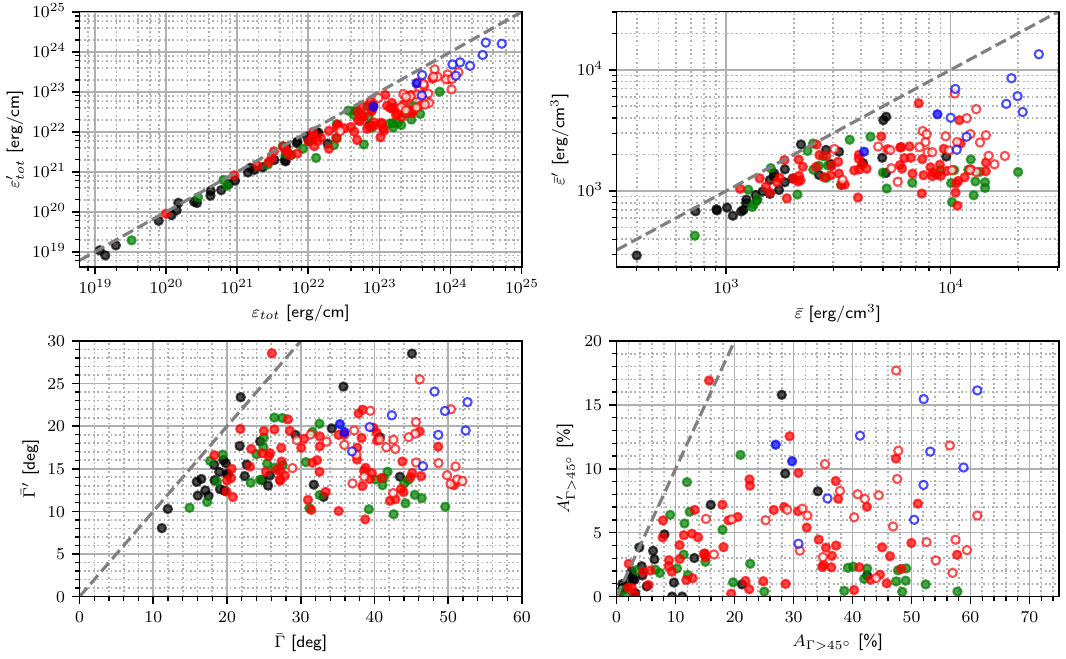}
    \caption{Scatterplots of the nominal (abscissa) vs. corrected (ordinate) SHARP parameter for: $\varepsilon_{tot}$ (top left), $\bar{\varepsilon}$ (top right), $\bar{\Gamma}$ (bottom left), and $A_{\Gamma>45^\circ}$ (bottom right). Points are colored according to the Hale classification of the primary active region within its respective SHARP: $\alpha$ (green), $\beta$ (red), and $\beta\delta$ (blue), with open symbols denoting SHARPs where the primary active region is given the $\gamma$ classification as well (e.g. open blue denotes a $\beta\gamma\delta$ region). SHARPs where the primary active region is not given a Hale classification are plotted in black. A dashed grey line denotes where the nominal and corrected parameter values would be equal.}
    \label{fig:scatter}
\end{figure*}
Figure \ref{fig:scatter} shows the results of our analysis -- in each panel, the abscissa represents the nominal value for the given SHARP parameter, while the ordinate represents the same quantity re-calculated using the solenoid GF. While the values of $\varepsilon_{tot}$ and $\varepsilon_{tot}'$ (top left) agree decently well, showing a Pearson correlation of $R=0.94$, this belies the underlying problem. Since the total excess energy is calculated as a sum over the whole active region (rather than as a mean or fractional quantity), it is highly correlated with the active region size regardless of the chosen reference field. Looking instead at the mean excess energy (top right), we see that $\bar{\varepsilon}$ and $\bar{\varepsilon}'$ differ significantly, showing a correlation of only $R=0.54$. In nearly all cases, we see that the points lie to the right of the dashed grey line marking the equality of the nominal and corrected values. This indicates that the SHARP pipeline systematically underestimates the strength of the horizontal potential field, consistent with the results shown in Figure \ref{fig:perf} (which shows that $\tilde{G}_B$ underestimates $B_\rho$ by a factor of 3). Similarly, the scatter plots of $\bar{\Gamma}$ against $\bar{\Gamma}'$ (bottom left) and $A_{\Gamma>45^\circ}$ against $A_{\Gamma>45^\circ}^\prime$ (bottom right) show that the SHARPs additionally overestimate the amount of photospheric shear in most active regions.

\begin{figure*}
    \centering
    \includegraphics[width=\linewidth]{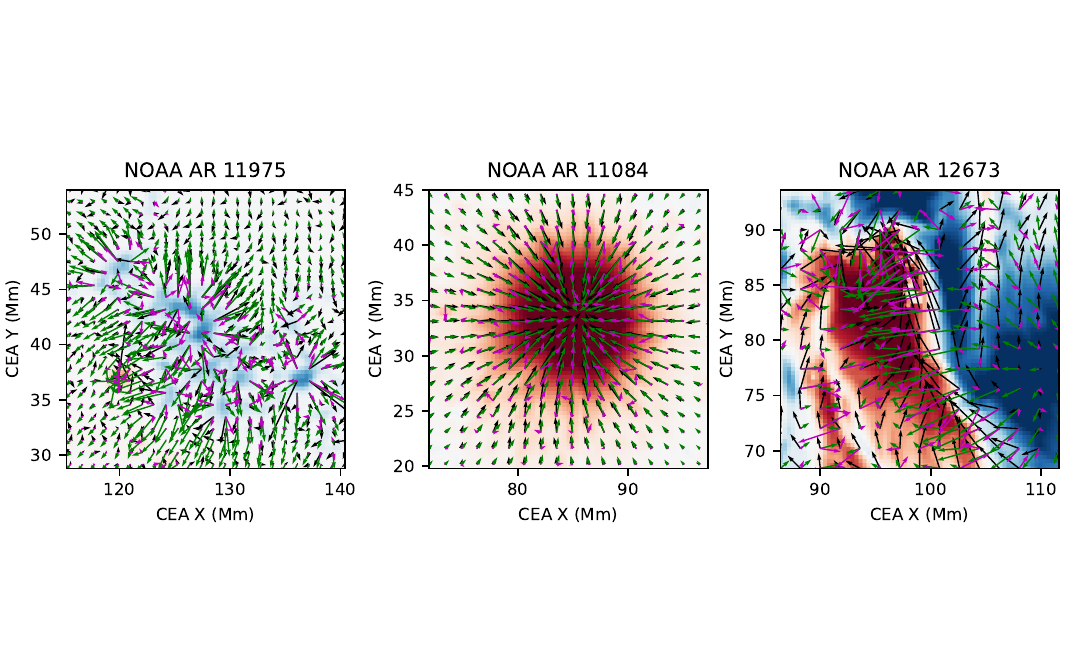}
    \caption{Vector magnetograms ($B_z$: red-blue shading, saturated at $\pm\SI{1500}{\gauss}$; $B_{x,y}$: black vectors) demonstrating the differences between the potential reference fields used in the calculation of the nominal (magenta vectors) and corrected (green) SHARP parameters in three active regions. \textit{Left}: part of NOAA AR 11975, as observed on 2014/02/06 at 18:48 UTC. \textit{Middle}: AR 11084, as observed on 2010/07/02 at 06:00 UTC. \textit{Right}: AR 12673, as observed on 2017/09/05 at 12:00 UTC. In the middle and right two panels, the black and green vectors have been scaled down by a factor of four relative to the magenta vectors, to maintain legibility of the underlying field structure.}
    \label{fig:examples}
\end{figure*}

The best agreement is seen in regions containing mostly network fields and plage fields, which are predominantly labeled as either $\alpha$ (for unipolar flux concentrations; green dots in Figure \ref{fig:scatter}) or $\beta$ (for bipolar regions; solid red dots), with the remainder being unclassified (black dots) and showing low-to-moderate excess energy ($\bar{\varepsilon}^\prime\lesssim\SI{1E3}{\erg\per\centi\meter\cubed}$) and shear ($\bar{\Gamma}^\prime\lesssim\SI{15}{\degree}$). One such region is shown in the left panel of Figure \ref{fig:examples} -- in such regions (which are comprised of sparsely distributed field of roughly uniform strength, analogous to the analytic model presented in Section \ref{sec:eval}) observed horizontal field (black vectors) is oriented quasi-radially away from (or towards) the various concentrations of magnetic flux, largely coincident with both the potential field calculated using the solenoid Green's function (red vectors) and the shallow monopole Green's function used by the SHARP pipeline (cyan vectors). Therefore, the nominal and corrected parameters for this region are relatively consistent ($\bar\varepsilon/\bar\varepsilon^\prime\approx1.7$, $\bar\Gamma/\bar\Gamma^\prime\approx1.5$, and $A_{\Gamma>45^\circ}/A_{\Gamma>45^\circ}^\prime\approx1.3$).

In regions with developed sunspots, such as the active region depicted in the middle panel of Figure \ref{fig:examples}, larger deviations arise. In this case the strongest field is concentrated in the sunspot umbra ($B_z\gtrsim\SI{3000}{\gauss}$), leading to a strong potential field with roughly azimuthal symmetry. The observed field is largely coincident with the solenoid potential field solution, leading to moderate levels of excess energy and shear. In contrast, the SHARP potential field is significantly weaker, especially in the umbral region where $B_z$ is strong but its gradient is weak. Furthermore, significant deviations in the shear angle can be seen in the sunspot periphery (e.g., $(X,Y)\approx(85,25)$), where the penumbral fine structure results in significant azimuthal variation in the normal field strength. In these regions, e.g., at the edge of a penumbral filament, the SHARP potential field may be oriented near-perpendicularly to the solenoid potential field -- significantly affecting the measured shear angle. These changes in the reference field manifest in significant differences between the nominal and corrected parameters for this case ($\bar\varepsilon/\bar\varepsilon^\prime\approx25$, $\bar\Gamma/\bar\Gamma^\prime\approx6.7$, and $A_{\Gamma>45^\circ}/A_{\Gamma>45^\circ}^\prime\approx410$).

Regions which display significantly non-potential fields (such as $\gamma$ and $\delta$ regions; unfilled and blue dots, respectively) seem to show somewhat better agreement in Figure \ref{fig:scatter}. These regions often show sharp, highly sheared polarity inversion lines (PILs) such as the one shown in the right panel of Figure \ref{fig:examples}. In such cases, the potential fields calculated using the solenoid and SHARP GF's again coincide, both being largely perpendicular to the PIL (although, the magnitude of the SHARP potential field is once again underestimated). Since the observed field is primarly oriented along the PIL, both the magnitude and shear angle of the non-potential field is accurately recovered in this area. However, the inaccuracies mentioned above regarding the potential field magnitude and angle in sunspots and plage still significantly affect the parameter calculations, which are performed over the whole active region ($\bar\varepsilon/\bar\varepsilon^\prime\approx1.1$, $\bar\Gamma/\bar\Gamma^\prime\approx1.6$, and $A_{\Gamma>45^\circ}/A_{\Gamma>45^\circ}^\prime\approx2.4$).

\begin{figure*}
    \centering
    \includegraphics[width=\linewidth]{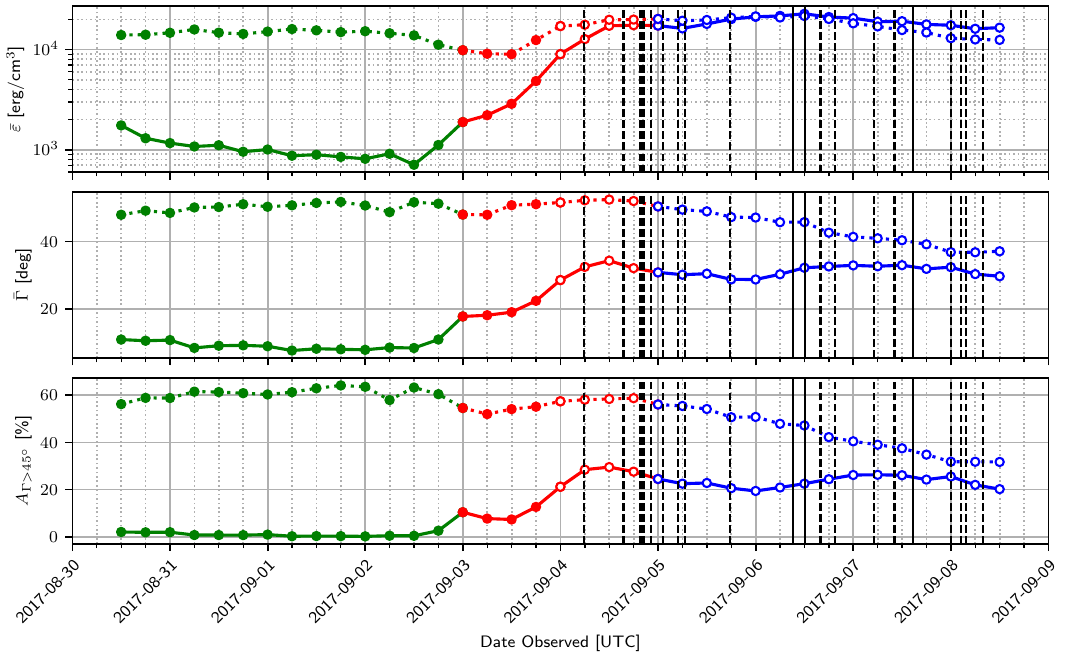}
    \caption{The secular evolution of $\bar{\varepsilon}$ (top), $\bar{\Gamma}$ (middle), and $A_{\Gamma>45^\circ}$ (bottom) for NOAA AR12673. The corrected (nominal) parameter values are shown using solid (dotted) lines, colored according to the active region Hale classification (as in Figure \ref{fig:scatter}). Vertical black lines denote the peak times of GOES M-class (dashed) and X-class (solid) solar flares associated with AR12673.}
    \label{fig:evo}
\end{figure*}

Finally, we emphasize that the errors in the SHARP parameters are highly case- and time-dependent. Figure \ref{fig:evo} shows the time evolution of the nominal (dotted line) and corrected (solid) values for $\bar{\varepsilon}$ (top), $\bar{\Gamma}$ (middle), and $A_{\Gamma>45^\circ}$ (bottom) for NOAA AR12673. Initially, AR12673 contained a single sunspot -- however, the emergence of complex, current-carrying flux beginning around 2017/09/02 at 18:00:00 UTC led it to rapidly develop from an $\alpha$ region into a $\beta\gamma\delta$ region. Examining the re-calculated parameters (solid lines), we see that the new flux emergence is associated with an increase in the excess energy and magnetic shear in the active region. This would be expected for a region developing from a near-potential configuration into a highly stressed state -- indeed, we see that significant flaring activity (vertical lines) only begins after the rise in these parameters. However, the SHARP values (dotted lines) tell a different story, where the parameters show very little evolution over the life of the active region  -- $\bar{\varepsilon}$ shows no overall trend (staying roughly constant to within a factor of two), while the magnetic shear of the region is actually found to decrease slightly.  This discrepancy highlights the importance of an accurate reference field in the calculation of these parameters -- while the corrected values indicate that photospheric shear and excess energy are highly predictive of flaring activity, the systematic errors in the nominal SHARP values renders them ineffective for this purpose. 

\section{Conclusions}\label{sec:conc}
In this work, we have presented a new, closed-form Green's function for the extrapolation of potential fields from the normal component of the magnetic field measured at the solar photosphere, in the local Cartesian approximation. Based on the field produced by a semi-infinite solenoid with a square cross-section (Equation \eqref{eqn:solenoidGF}), this model outperforms the usual ``submerged monopole'' approach introduced by \citet{sakurai} in reproducing the normal and transverse potential field of a known potential test model. In particular, the solenoid GF is designed to preserve the distribution of magnetic flux on the lower boundary to machine precision -- in comparison the use of a submerged monopole source leads to the leakage of magnetic flux between adjacent grid cells, leading to an imperfect match to the prescribed boundary condition (and therefore an inaccurate potential field). 

While this effect can be mitigated through the use of a shallow monopole sourdce \citep[e.g.,][]{bobra}, large numerical errors may result if the GF becomes under-resolved on the observational grid. By using the solenoid GF to re-calculate several SHARP parameters, we find that the numerical errors introduced by the use of the shallow-monopole solution in the SHARP pipeline leads to inaccurate estimates of the photospheric shear and excess energy density. The magnitude of the errors vary significantly from active region to active region and even throughout the evolution of an individual region, severely impacting their utility as predictors of solar activity. This finding has significant implications for statistical and machine-learning studies of the Sun which use the SHARP parameters as inputs -- should such models be re-evaluated/retrained using corrected values for these parameters, they may see improved performance. 

\begin{acknowledgements}
    The authors thank P. Schuck, G. Barnes, and K.D. Leka for many helpful discussions during the preparation of this manuscript.
    
    JRS was supported by the Office of Naval Research and supported in part by an appointment to the NRC Research Associateship Program at  the Naval Research Laboratory administered by the Fellowships Office of the National Academies of Sciences, Engineering, and Medicine. MGL was supported by the Office of Naval Research and by the NASA Living with a Star program under the FST topic ``Towards a Quantitative Description of the Magnetic Origins of the Corona and Inner Heliosphere,'' via Inter Agency Agreement NNH23OB19A to NRL.
\end{acknowledgements}
\bibliography{refs}
\bibliographystyle{aasjournalv7}
\end{document}